\documentclass[%preprint,           % Format : preprint, twocolumn
               twocolumn,
               noshowpacs,          % Pacs : showpacs, noshowpacs
               nopreprintnumbers,     % Preprint: preprintnumbers,
               aps,                 % Society:
               prd,                 % Journal Style : pra, prb, prc, prd, pre,
               a4paper,             % Size : a4paper
               nofootinbib,         % Footnote: footinbib, nofootinbib
               tightenlines,        % Remove additional spaces in a line
               floats,floatfix,      % Floating pictures and tables
               10pt
]{revtex4-2}
\usepackage{amsmath,amsfonts,amssymb,bbm,mathrsfs}
\usepackage{tensor}
\usepackage[T1]{fontenc}
\usepackage[utf8]{inputenc}
\usepackage{lmodern}
\usepackage{color}
\usepackage{collref}
\usepackage{graphicx}
\usepackage{tikz}
\usetikzlibrary{arrows.meta,calc,decorations.markings}
\allowdisplaybreaks[1]

\usepackage{hyperref}
\hypersetup{
colorlinks=true,
linktoc=page,    %set to all if you want both sections and subsections linked
linkcolor=blue,
citecolor=blue,
urlcolor=blue,%magenta,
colorlinks=true
}

\newcommand{\be}{\begin{equation}}
\newcommand{\ee}{\end{equation}}
\newcommand{\bea}{\begin{eqnarray}}
\newcommand{\eea}{\end{eqnarray}}

\def\cM{{\cal M}}

\newcommand*\xbar[1]{%
  \hbox{%
    \vbox{%
      \hrule height 0.5pt % The actual bar
      \kern0.3ex%         % Distance between bar and symbol
      \hbox{%
        \kern-0.0em%      % Shortening on the left side
        \ensuremath{#1}%
        \kern-0.0em%      % Shortening on the right side
      }%
    }%
  }%
}

\definecolor{boundaryred}{RGB}{205,35,35}
\definecolor{sliceblue}{RGB}{24,118,210}
\definecolor{initialblack}{RGB}{35,35,35}
\definecolor{cornerpurple}{RGB}{118,70,170}
\definecolor{softblue}{RGB}{214,232,250}
\definecolor{softgray}{RGB}{125,130,138}

\newcommand{\dd}{\mathrm d}
\newcommand{\ii}{\mathrm i}

\newcommand{\scri}{\mathcal{I}}

\begin{document}

\title{\Large{Characteristic-characteristic evolution and nonlinear memory at black hole horizons and null infinity}}
% \title{Nonlinear Black Hole Hair Implanting}

\author{Jia Du$^{1}$}
\email{dujia22@mails.ucas.ac.cn}

\author{Delong Kong$^{1}$}
\email{kongdelong22@mails.ucas.ac.cn}

\author{Pujian Mao$^2$}
\email{pjmao@tju.edu.cn}

\author{Yu Tian$^{1,3}$}
\email{ytian@ucas.ac.cn}

\author{Hongbao Zhang$^{4,5}$}
\email{hongbaozhang@bnu.edu.cn}

\affiliation{
$^1$School of Physical Sciences, University of Chinese Academy of Sciences, Beijing 100049, China 
\vspace{0.15cm}
\\
$^2$Center for Joint Quantum Studies, Department of Physics, School of Science, Tianjin University, 135 Yaguan Road, Tianjin 300350, China
\vspace{0.15cm}
\\
$^3$
Institute of Theoretical Physics, Chinese Academy of Sciences, Beijing 100190, China
\vspace{0.15cm}
\\
$^4$School of Physics and Astronomy, Beijing Normal University, Beijing 100875, China
\vspace{0.15cm}
\\
$^5$Key Laboratory of Multiscale Spin Physics, Ministry of Education, Beijing Normal University, Beijing 100875, China
\vspace{0.15cm}
}

\begin{abstract}

In this paper, we develop a characteristic-characteristic evolution scheme by matching two characteristic evolutions formulated in ingoing and outgoing Bondi-Sachs coordinates. Using this scheme, we numerically investigate the fully nonlinear scattering of quadrupolar wave packets by a Schwarzschild black hole and the resulting gravitational memory at the dynamical apparent horizon, the event horizon, and null infinity. Our simulations reveal that magnetic-type memory arises on both horizons even when the incident wave contains only electric-type modes, which highlights the nonlinear generation of horizon memory. For incident wave packets carrying no angular momentum, the electric-type horizon memory exhibits a quadratic response to the wave amplitude, whereas the magnetic-type horizon memory exhibits a cubic response. When the incident waves spin up the black hole, however, the dominant magnetic response becomes quadratic.

\end{abstract}
\maketitle

\section{Introduction}

The celebrated black hole no-hair theorem \cite{Hawking:1973uf,Carter:1971zc,Robinson:1975bv,Chrusciel:2008js,Alexakis:2010nsf} establishes the remarkable simplicity of stationary black holes. Under appropriate assumptions, the exterior geometry is uniquely characterized by mass and angular momentum, which provides a powerful characterization of the possible stationary endpoints of gravitational evolution. The apparent simplicity of the final black hole geometry raises a crucial question that how much information about the initial configuration is retained in the asymptotic properties of spacetime and the outgoing radiation. In the semiclassical description of black hole evaporation, Hawking radiation is approximately thermal \cite{Hawking:1974rv,Hawking:1975vcx,Hawking:1976ra}. If information about the initial state is not preserved throughout the complete evolution, this would imply a loss of information during evaporation, giving rise to the notorious black hole information paradox \cite{Hawking:1974rv,Hawking:1975vcx,Hawking:1976ra}.

Gravitational radiation includes non-oscillatory contributions, which is known as gravitational memory \cite{Zeldovich:1974gvh,Braginsky:1986ia,1987Natur}. The memory effect is a generic feature of gravitational radiation at the nonlinear level \cite{Christodoulou:1991cr,Wiseman:1991ss,Thorne:1992sdb,Frauendiener:1992dmu}. Gravitational memory has been extensively studied as an observable of the asymptotic gravitational waveform at null infinity, e.g., \cite{Sago:2004pn,Favata:2008yd,Favata:2009ii,Pollney:2010hs,Lasky:2016knh,Hubner:2019sly,Boersma:2020gxx,Grant:2022bla,Goncharov:2023woe,Gasparotto:2023fcg,Inchauspe:2024ibs,Georgoudis:2025vkk}. However, its implications for the final black hole spacetime have received comparatively little attention until recently.

In their seminal work \cite{Strominger:2014pwa}, Strominger and Zhiboedov argued that the passage of gravitational radiation induces a transition between distinct gravitational vacua, which is characterized by the gravitational memory effect. These vacua are related by asymptotic symmetry transformations \cite{Strominger:2014pwa}, namely Bondi-Metzner-Sachs (BMS) transformations \cite{Bondi:1962px,Sachs:1962wk,Sachs:1962zza}. Their work thus indicates that gravitational states related by BMS transformations can be physically inequivalent \cite{Strominger:2014pwa}, thereby raising the critical question of whether the known black hole hairs provide a complete characterization of the information encoded in the final stationary states of gravitational evolution.

Moreover, in the presence of a black hole, null infinity does not exhaust the future null boundary of the spacetime. The event horizon constitutes an additional null boundary, forming the inner boundary of the exterior region. Black hole horizons share many features with null infinity. In particular, a notion of memory can also be defined on the event horizon \cite{Donnay:2018ckb,Rahman:2019bmk}. The physical transitions associated with horizon memory can be described in terms of near-horizon symmetries, which were studied earlier in \cite{Donnay:2015abr,Donnay:2016ejv,Chandrasekaran:2018aop}.

Asymptotic symmetries at null infinity and near-horizon symmetries provide two related symmetry structures associated with the soft degrees of freedom of black holes, which are referred to as black hole soft hairs \cite{Hawking:2016msc}. These additional degrees of freedom have been proposed as a possible means of encoding information about the initial state of a gravitational system in the final black hole configuration \cite{Hawking:2016msc,strominger:2017zoo}, thereby offering a possible avenue for addressing the black hole information paradox without contradicting the no-hair theorem.

Nevertheless, the soft-hair proposal has not yet provided a complete resolution of the information paradox. Although asymptotic and near-horizon symmetry transformations can generate physically inequivalent final solutions \cite{Compere:2016jwb,Compere:2016hzt,Hawking:2016sgy,Haco:2018ske}, the existence of these solutions alone does not explain how information contained in the initial configuration is encoded in the final soft hair. In particular, the dynamical mechanism connecting the initial configuration to the final soft-hair configuration remains unclear.\footnote{This issue is particularly important because the information paradox can be formulated in terms of dressed hard states and therefore cannot be resolved merely by specifying the possible configurations of the soft sector generated by asymptotic symmetry transformations \cite{Mirbabayi:2016axw,Bousso:2017dny,Bousso:2017rsx}.} Addressing this question requires a more complete understanding of black hole evolution and its interplay with gravitational memory at both null infinity and the event horizon. The aim of the present work is to address this crucial gap.

In this paper, we perform numerical simulations of the scattering of quadrupolar wave packets by a Schwarzschild black hole. The fully nonlinear evolution of this process gives rise to gravitational memory at three distinct boundaries: the dynamical apparent horizon (AH), the event horizon (EH), and future null infinity $\scri^+$. Since gravitational memory at the horizons and at null infinity is most naturally formulated using a null foliation of spacetime, existing numerical frameworks, such as Cauchy-characteristic extraction (CCE)~\cite{Bishop:1996gt,Bishop:2016lgv,Moxon:2020gha,Moxon:2021gbv}, Cauchy-characteristic matching (CCM)~\cite{Ma:2023qjn,Ma:2025Tails}, and Cauchy-hyperboloidal matching (CHM)~\cite{Zenginoglu:2026Matching}, which retain Cauchy evolution in the horizon region, are not ideally suited to our purpose.

Our approach exploits two complementary features of the Bondi-Sachs (BS) formalism~\cite{Bondi:1962px,Sachs:1962wk,Madler:2016xju}: ingoing null hypersurfaces can cross the future horizon~\cite{StableCharacteristicEvolution1998,Papadopoulos:2002Harmonics}, while outgoing null hypersurfaces extend to null infinity~\cite{Bishop:1997ik,Winicour:2005eoq}. Building on these features, we independently developed a simple and efficient characteristic-characteristic evolution (ChChE) scheme, in which the ingoing and outgoing characteristic evolutions are directly matched across a timelike worldtube, without imposing any spacetime symmetry assumptions~\cite{Lehner:2000Matching}.

During the dynamical evolution, the apparent horizon provides a quasi-local characterization of the black-hole boundary, whose evolution responds to infalling radiation. We extend the geometric definition of event horizon memory \cite{Donnay:2018ckb,Rahman:2019bmk} to the apparent horizon. This extension allows us to investigate gravitational memory at all three boundaries within a unified framework.

We use ChChE to investigate the gravitational memory effect associated with the scattering of quadrupolar wave packets by a Schwarzschild black hole. For initial wave packets carrying no net angular momentum, we find that both the AH and the EH exhibit magnetic memory, whereas the memory at null infinity is purely electric. On all three boundaries, the electric memory is dominated by the axisymmetric quadrupole mode, while the magnetic memory on the AH and EH is dominated by the octupole mode. The latter provides direct numerical evidence of nonlinear horizon memory generated by the Einstein equations.

By varying the amplitude of the incident wave packet, we find that the leading-order response of the electric horizon memory is quadratic in the wave amplitude, whereas that of the magnetic horizon memory is cubic. We further investigate the effect of net angular momentum from the wave packets that spin up the black hole, which leads to similar memory modes at all three boundaries. However, in this case, the amplitude dependence of the magnetic memory mode becomes quadratic.

\section{Characteristic-characteristic matching formalism}
\begin{figure}[htbp]
\centering
\includegraphics[width=0.8\columnwidth]{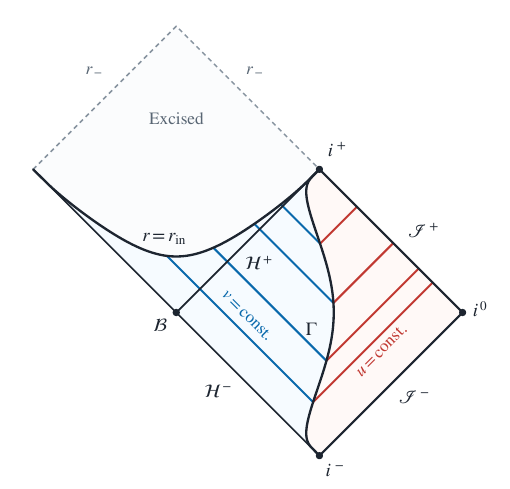}
\caption{The ingoing and outgoing null hypersurfaces are matched across a timelike worldtube $\Gamma$ at $r=R_\Gamma=\mathrm{const.}$ The ingoing hypersurfaces (blue) cross the event horizon $\mathcal{H}^+$ and terminate at the spacelike inner boundary $r=r_{\mathrm{in}}$, while the outgoing hypersurfaces (red) extend from $\Gamma$ to future null infinity $\mathscr{I}^+$.}
\label{fig:bs_foliation}
\end{figure}

To connect the geometry of black hole horizon $\mathcal{H}^{+}$ and null infinity $\mathcal{I}^{+}$, we foliate the spacetime by ingoing and outgoing null hypersurfaces and match them across a timelike worldtube $\Gamma$ at a fixed finite radius $R_{\Gamma}$, as shown in Fig.~\ref{fig:bs_foliation}. 

We write $[X]:=X_{\mathrm{out}}-X_{\mathrm{in}}$ for the jump of a quantity on the worldtube $\Gamma$. Both unit normals $n$ point towards the exterior, and we define $\mathcal K_{ab}=e_a{}^\mu e_b{}^\nu\nabla_\mu n_\nu$, where
$e_a{}^\mu$ are the tangent vectors of the worldtube. In the absence of a surface layer, the induced metric, extrinsic curvature, and normal stress-energy flux satisfy \cite{SingularHypersurfacesThin1966}
\begin{equation}
 [g_{\mu\nu}e_a{}^\mu e_b{}^\nu]=0,\quad
 [\mathcal K_{ab}]=0,\quad [n^\mu T_{\mu\nu}]=0 .
 \label{eq:junction_conditions}
\end{equation}
The last condition follows from stress-energy conservation across $\Gamma$ (see Appendix~\ref{sec:em_matching} for an example involving a scalar field).

The junction conditions in Eq.~\eqref{eq:junction_conditions} are geometric and can be imposed in any coordinate system. For the characteristic evolution considered here, we choose the Bondi--Sachs gauge~\cite{Bondi:1962px,Sachs:1962wk} on both sides of $\Gamma$ and write the metric as
\begin{align}
 \mathrm{d}s^2
   ={}&-\frac{V}{r}e^{2\beta}\,\mathrm{d}\tau^2
       +2\epsilon e^{2\beta}\,\mathrm{d}\tau\,\mathrm{d}r\notag\\
   &+r^2h_{AB}(\mathrm{d}x^A-U^A\mathrm{d}\tau)
              (\mathrm{d}x^B-U^B\mathrm{d}\tau),
 \label{eq:bs_metric}
\end{align}
with $g^{\tau\tau}=g^{\tau A}=0$ and $\det h_{AB}=\det q_{AB}$, where $q_{AB}$ is the unit-sphere metric. We take $(\tau,\epsilon)=(v,+1)$ in the ingoing patch and $(u,-1)$ in the outgoing patch. To write the radial equation for $U^A$ in first order form, we introduce $Q_A=r^3e^{-2\beta}h_{AB}\partial_r U^B$. The details of the equations of motion in BS gauge are presented in Appendix~\ref{sec:BS_radial_hierarchy}.

On $\Gamma$ we synchronize the two null times and identify the angular labels,
\begin{equation}
 v|_\Gamma=u|_\Gamma=t,\quad x^A|_{\Gamma,\mathrm{in}}=x^A|_{\Gamma,\mathrm{out}}.\label{eq:coord_match}
\end{equation}
Continuity of the induced metric then gives
\begin{equation}
e^{2\beta_{\mathrm{out}}}V_{\mathrm{out}}=e^{2\beta_{\mathrm{in}}}V_{\mathrm{in}},\quad U^A_{\mathrm{out}}=U^A_{\mathrm{in}}, \quad h_{AB}^{\mathrm{out}}=h_{AB}^{\mathrm{in}}.
 \label{eq:em_junction_lapse}
\end{equation}
Combining these relations with continuity of the extrinsic curvature yields
\begin{align}
 \beta_{\mathrm{out}}&=\beta_{\mathrm{in}}
                 +\frac{1}{2}\log(V_{\mathrm{in}}/V_{\mathrm{out}}),
 \label{eq:beta_matching}\\
 Q_A^{\mathrm{out}}&=Q_A^{\mathrm{in}}-R_\Gamma D_A\log
             \frac{V_{\mathrm{in}}V_{\mathrm{out}}}{R_\Gamma^2},
 \label{eq:Q_matching}\\
  V_{\mathrm{out}}&=V_{\mathrm{in}}+R_\Gamma^2D_AU^A,
 \label{eq:V_matching}\\
 \partial_t h_{AB}\big|_{\Gamma} &=\frac{V_{\mathrm{out}}\partial_{r_{\mathrm{out}}}h_{AB}^{\mathrm{out}}
           -V_{\mathrm{in}}\partial_{r_{\mathrm{in}}}h_{AB}^{\mathrm{in}}}
          {2R_\Gamma}
           \notag\\
   &\qquad-(\mathcal L_U h)_{AB}+(D_CU^C)h_{AB},
 \label{eq:hdot_at_Gamma}
\end{align}
where $D_{A}$ is the covariant derivative on the sphere and $\mathcal{L}_{U}$ is the Lie derivative along $U^{A}$.  Equations~\eqref{eq:Q_matching}--\eqref{eq:hdot_at_Gamma} follow from matching the mixed time-angular components, the angular trace, and the trace-free angular part of $\mathcal{K}_{ab}$, respectively. The remaining condition $[\mathcal{K}_{tt}]=0$ follows from the normal Einstein constraint. The derivation of those relations are detailed in Appendix~\ref{sec:em_matching}.

The matching conditions above uniquely fix the relations between two groups of BS data. To specify a solution to the equation of motion, one should further impose boundary conditions. In this work, we adopt the asymptotically flat condition at future null infinity by choosing an inertial Bondi frame in which
$h_{AB}=q_{AB}+C_{AB}/r+O(r^{-2})$, $\beta=O(r^{-2})$, and $U^A=O(r^{-2})$.
Alternatively, one can impose boundary conditions on $\Gamma$ to simplify the matching relations, though this generally changes the asymptotic form of the metric functions at $\scri^+$. See Appendix~\ref{sec:em_outgoing_bondi_gauge} for a more detailed illustration.

\section{Event horizon memory v.s. apparent horizon memory.}
\label{sec:def_memory}

We use a common definition of memory for the event horizon and the apparent horizon tube. Let $\mathcal{N}_v$ denote the ingoing Bondi--Sachs null hypersurface of constant advanced time $v$. For either the event horizon or the apparent horizon tube $\mathcal{H}$, we consider a smooth portion foliated by the spacelike two-dimensional cuts $S_v=\mathcal{H}\cap\mathcal{N}_v$. We denote the metric induced on $S_v$ by $\gamma_{AB}(v)=r^2h_{AB}$ and the area of $S_v$ by $\mathcal{A}(v)=\int_{S_v}\sqrt{\det\gamma_{AB}}\,\dd^2 x$. On each $\mathcal{N}_v$, we take the AH to be the outermost closed surface with vanishing outgoing null expansion and negative ingoing null expansion.

\begin{figure}
    \centering
    \includegraphics[width=0.8\linewidth]{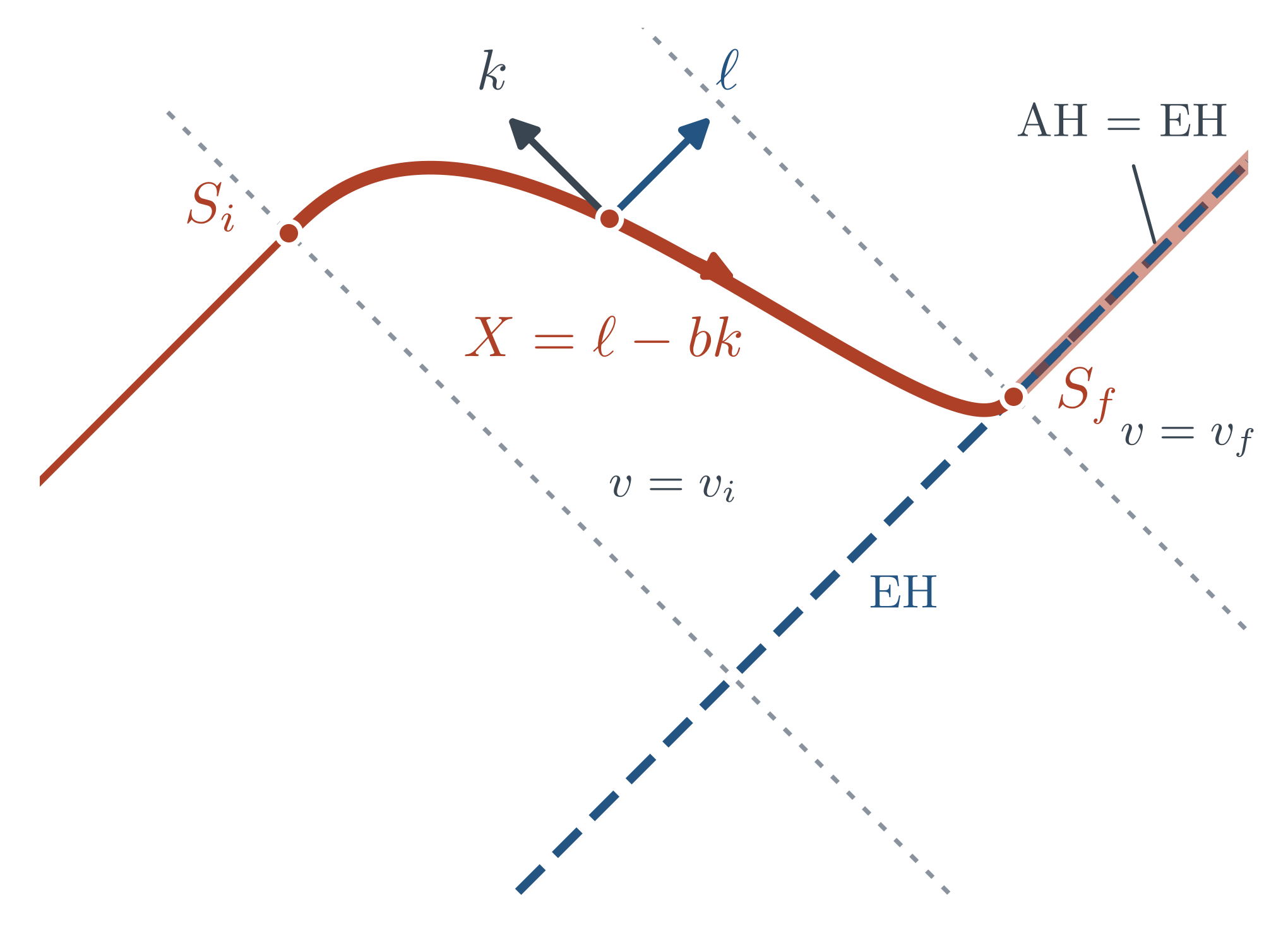}
    \caption{Transport along the AH tube (solid red) and the EH
    (dashed blue). The dotted lines represent ingoing null hypersurfaces.
    The red arrow shows $X=\ell-bk$, tangent to the AH tube and
    orthogonal to its cuts. Each integral curve of $X$ connects a
    point on $S_i=S_{v_0}$ to a point on $S_f=S_{v_1}$.
    On the EH the corresponding map follows
    the null generators.}
    \label{fig:eh_ah_null_normals}
\end{figure}

To identify points on successive cuts, we use the unique vector field $X^\mu$ tangent to $\mathcal{H}$, orthogonal to $S_v$, and normalized by $X^\mu\nabla_\mu v=1$. In Fig.~\ref{fig:eh_ah_null_normals}, $\ell^\mu$ and $k^\mu$ denote the future-directed outgoing and ingoing null normals to $S_v$, respectively, with $\ell^\mu\nabla_\mu v=1$ and $\ell^\mu k_\mu=-1$. Since $k^\mu$ is tangent to $\mathcal{N}_v$, we can write $X^\mu=\ell^\mu-bk^\mu$, where tangency to $\mathcal{H}$ fixes $b$. On the EH, $b=0$ and $X^\mu=\ell^\mu$ is the null generator. On the AH tube, $X^\mu X_\mu=2b$, so $b>0$ wherever the tube is spacelike.

Let $\Phi_{01}\colon S_{v_0}\to S_{v_1}$ be the map obtained by following the integral curves of $X^\mu$ from $S_{v_0}$ to $S_{v_1}$, with $v_0<v_1$. We define the memory tensor on $S_{v_0}$ by 
\begin{equation}
 \Delta^{\mathcal{H}}_{AB}
 := \frac{1}{2}
   \left[
\left(\Phi_{01}^{*}\gamma(v_1)\right)_{AB}
     - \gamma_{AB}(v_0)
   \right],
 \quad
 \mathcal{H}\in\{\mathrm{EH},\mathrm{AH}\},
 \label{eq:horizon_endpoint_memory}
\end{equation}
where $\Phi_{01}^{*}$ is the pull-back map. For neighboring points on $S_{v_0}$ with coordinate separation $\mathrm{d}y^A$, the change in their squared infinitesimal separation after transport to $S_{v_1}$ is $2\Delta^{\mathcal{H}}_{AB}\,\mathrm{d}y^A\mathrm{d}y^B$. The tensor therefore retains both area and shape changes. 

On the EH, Eq.~\eqref{eq:horizon_endpoint_memory} reduces to the definition of Rahman and Wald~\cite{Rahman:2019bmk} for cuts in the early and late stationary eras. On the AH tube, we extend the same construction by transporting points along the cut-orthogonal evolution vector $X^\mu$ defined above.

The null infinity memory can be recovered from a limiting case. Apply Eq.~\eqref{eq:horizon_endpoint_memory} to a timelike worldtube $r=R$ and denote the result by $\Delta^{(R)}_{AB}$. By Eq.~\eqref{eq:bs_metric}, the cut-orthogonal vector $X=\partial_u+U^A\partial_A$ approaches the generator $\partial_u$ as $R\to\infty$. Indeed, $U^A=O(R^{-2})$ in an inertial Bondi frame, so the transport map $\Phi_R$ over a fixed interval $[u_i,u_f]$ satisfies $\Phi_R^*q_{AB}-q_{AB}=O(R^{-2})$. In $\gamma_{AB}=R^2q_{AB}+RC_{AB}+O(1)$, the first term thus contributes only $O(1)$ to the metric difference, leaving the change in Bondi shear at order $R$~\cite{Strominger:2014pwa}.
It follows that
\begin{align}
 \Delta_{AB}^{\scri^+}
 &=\lim_{R\to\infty}\frac{\Delta_{AB}^{(R)}}{R}\notag\\
 &=\frac{1}{2}\left[C_{AB}(u_f)-C_{AB}(u_i)\right]
 =\frac{1}{2}\int_{u_i}^{u_f} N_{AB}\,\dd u ,
 \label{eq:scri_endpoint_memory}
\end{align}
where $N_{AB}=\partial_u C_{AB}$.

We use the unit sphere of angular labels as the reference geometry for the harmonic decomposition on each boundary. On the horizons, $\gamma_{AB}$ enters in the definition of memory, while $q_{AB}$ determines the trace, and the electric and magnetic decompositions. Suppressing the boundary label, we denote the trace by $T=q^{AB}\Delta_{AB}$ and decompose the memory tensor as
\begin{align}
 \Delta_{AB}
 &= \frac{1}{2}T q_{AB}
 + \left(D_A D_B-\frac{1}{2}q_{AB}D^2\right)E \notag\\
 &\quad + \epsilon_{C(A}D_{B)}D^C B .
 \label{eq:initial_frame_strain}
\end{align}
Here $D_A$ and $\epsilon_{AB}$ are the covariant derivative and area form associated with the standard unit sphere metric $q_{AB}$, with $\epsilon_{\theta\phi}=\sin\theta$. We denote the spherical harmonic coefficients of $E$ and $B$ by $E_{\ell m}$ and $B_{\ell m}$, respectively. We set the monopole and dipole modes of the electric and magnetic potentials $E$ and $B$ to zero since they do not contribute to $\Delta_{AB}$.
On each horizon the angular labels belong to the initial cut $S_{v_0}$. At $\scri^+$ we use the angles of the fixed Bondi frame. At $\scri^+$ the trace $T$ vanishes because the Bondi shear is trace-free. If both cuts lie in stationary vacuum regions, the magnetic part also vanishes, leaving $\Delta_{AB}^{\scri^+}$ purely electric~\cite{Winicour:2014ska,Flanagan:2015pxa}.

\section{Numerical results of nonlinear gravitational evolution}

Let $J=\frac12 q^A q^B h_{AB}$, where $q^A$ is the unit-sphere dyad $q^A=-(1,i \csc\theta)$. On the initial ingoing null hypersurface $v=0$, we set $J_{\mathrm{in}}=0$. On the outgoing null hypersurface $u=0$,
we prescribe a gravitational wave packet,
\begin{gather}
 J_{\mathrm{out}}(0,z,\theta,\phi)
 = f(z)\sum_{\ell,m} A_{\ell m}\,{}_{2}Y_{\ell m}(\theta,\phi),
 \label{eq:init_data_J}\\
 f(z)=z^3(1-z)^3
 \exp\!\left[-\frac{(z-z_c)^2}{2\sigma_z^2}\right]
 e^{\ii k(z-z_c)} .
 \label{eq:radial_packet_profile}
\end{gather}
where $z=R_\Gamma/r$. The profile vanishes at $\Gamma$ and gives zero initial Bondi shear. In matching the two regions, we choose the mass and angular-momentum aspects so that the initial AH is a round sphere at $r=2\cM$ with vanishing outgoing null shear, where $\cM$ is the initial black hole mass.

\begin{table}[h]
 \caption{Initial wave packet parameters and ratios of absorbed to radiated energy and angular momentum for Schwarzschild to Schwarzschild and Schwarzschild to Kerr scattering. Both families use $R_\Gamma=10\cM$, $z_c=0.50$, $\sigma_z=0.115$, and $k=31$ in Eq.~\eqref{eq:radial_packet_profile}.}
 \label{tab:packet_parameters}
 \small
 \renewcommand{\arraystretch}{1.3}
 \setlength{\tabcolsep}{3pt}
 \begin{ruledtabular}
  \begin{tabular}{@{}lcccc@{}}
   Transition & $(s,\ell,m)$ & $A$ &
   $E_{\mathrm{abs}}/E_{\mathrm{rad}}$ &
   $\mathcal{J}_{\mathrm{abs}}/\mathcal{J}_{\mathrm{rad}}$ \\
   \hline
   Schw $\to$ Schw & $(2,2,\pm2)$ & $0.1$--$0.8$ & $\simeq 1.02$ & --- \\
   Schw $\to$ Kerr & $(2,2,\pm2)$ & $0.2,\,0.4,\,0.8$ & $\simeq 1.02$ & $\simeq 0.61$
  \end{tabular}
 \end{ruledtabular}
\end{table}

\subsection{Schwarzschild to Schwarzschild scattering}
\begin{figure*}[t]
 \centering
 \includegraphics[width=\textwidth]{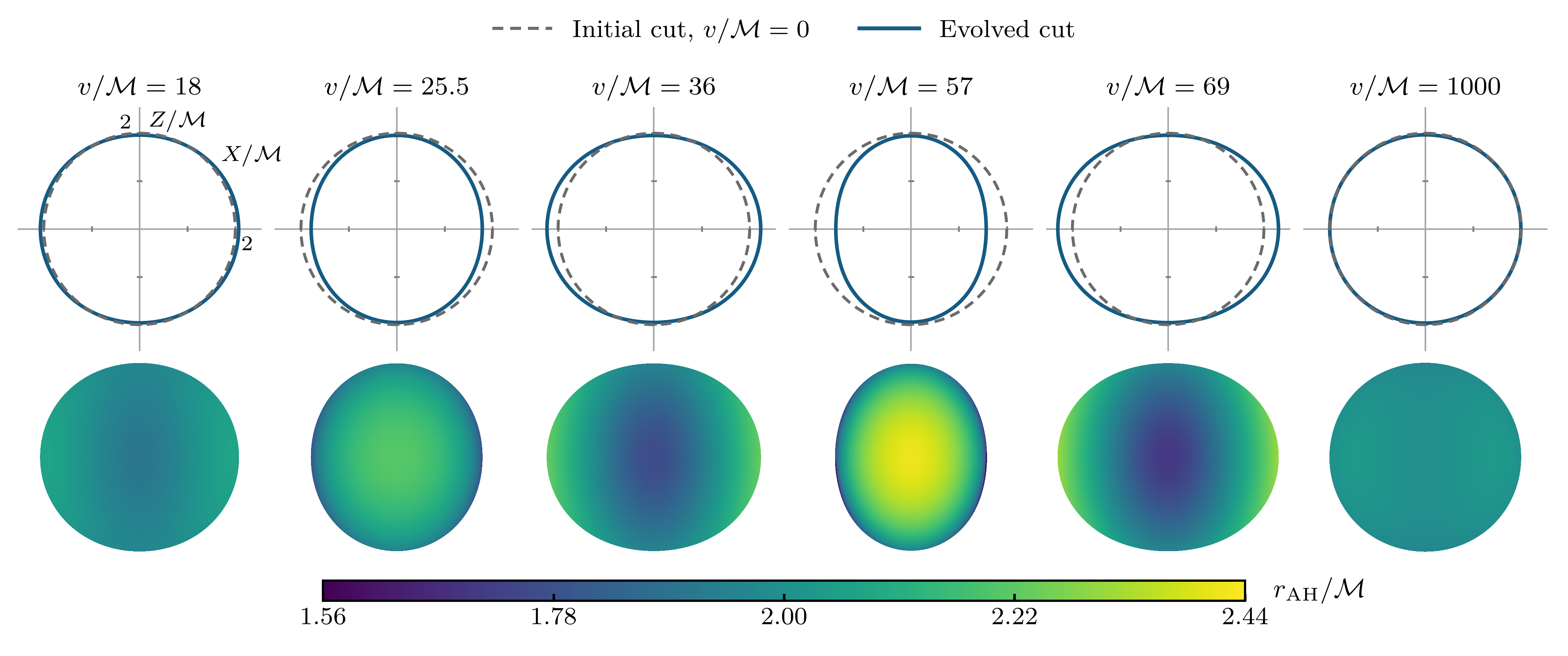}
 \caption{Apparent horizon of the $A=0.80$ run at six advanced times.
 The top row compares each meridional section at $\phi=0,\pi$
 with the initial AH (dashed). The bottom row shows the same cuts
 viewed from the negative $Y$ axis and colored by $r_{\mathrm{AH}}/\cM$.}
 \label{fig:equal_ah_cuts}
\end{figure*}

For packets with zero net angular momentum, we use
$\operatorname{Re}f(z)$ and retain only
$A_{2,2}=A_{2,-2}\equiv A/\sqrt{2}$. Reflection symmetry in each
coordinate plane ensures zero net angular momentum and no recoil. We match at $R_\Gamma=10\cM$ and center the packet at $r_c=20\cM$.
Table~\ref{tab:packet_parameters} summarizes the amplitude scans
and the corresponding energy and angular momentum balance.

For the real wave packets studied here, we find that the remnant is nearly stationary by $u_f=v_f=1000\cM$, as the Bondi news is negligible and the Bondi shear and AH profile have stabilized.

\begin{figure}[t]
 \centering
 \includegraphics[width=\linewidth]{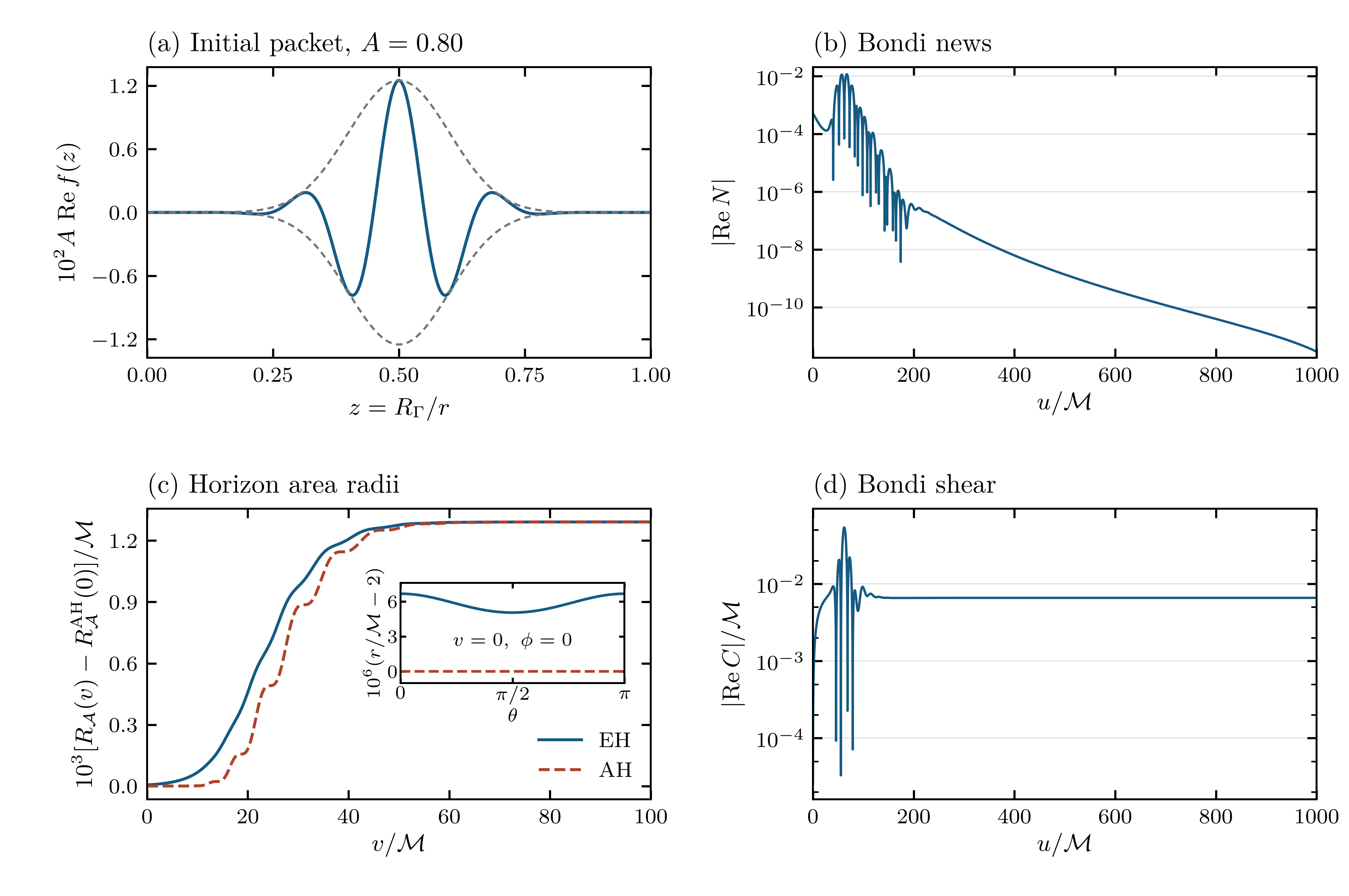}
 \caption{Scattering of the $A=0.80$ packet.
 (a) Initial radial profile and its envelopes (dashed).
 (b) Absolute value of the real part of the Bondi news $N$
 at $(\theta,\phi)=(\pi/2,0)$.
 (c) EH and AH area radii relative to the initial AH area radius.
 Here $R_{\mathcal{A}}=\sqrt{\mathcal{A}/(4\pi)}$, where $\mathcal{A}$ is the
 area of the corresponding horizon cut. The inset resolves the
 initial separation by plotting the coordinate radii of the two
 horizons along the meridian $\phi=0$ at $v=0$.
 (d) Absolute value of the real part of the Bondi shear $C$
 in the same direction as in (b).}
 \label{fig:equal_scattering}
\end{figure}

We follow a single gravitational wave packet with $A=0.80$ as it scatters off a Schwarzschild black hole of mass $\cM$ as illustrated in Fig.~\ref{fig:equal_scattering}(a). The black hole absorbs roughly half of the incident energy, while the rest escapes to $\scri^+$. In Fig.~\ref{fig:equal_scattering}(b), it is shown that the Bondi news $N=\partial_u C$, where $C=\tfrac{1}{2}q^Aq^BC_{AB}$, exhibits a main pulse followed by damped oscillations consistent with the fundamental $\ell=2$ quasinormal mode of the remnant. This ringdown gives way to a more slowly decaying late-time
tail~\cite{QuasinormalModesBlack2009}.

While the Bondi news $N$ decays to zero (numerically,
$\max_{\theta,\phi}\lvert N\rvert<6\times10^{-12}$ on the final cut), the shear $C$ settles to a nonzero value as illustrated in Fig.~\ref{fig:equal_scattering}(d). The wave thus leaves a permanent change in the asymptotic strain. In our initially fixed Bondi frame, $C_{AB}(0)=0$, the memory tensor at $\scri^+$ is simply $\Delta_{AB}^{\scri^+}=\tfrac{1}{2}C_{AB}(u_f)$ given by Eq.~\eqref{eq:scri_endpoint_memory}.

The absorbed part of the wave increases the areas of both horizons as demonstrated in Fig.~\ref{fig:equal_scattering}(c). By tracing the outgoing null hypersurface backward from the final AH as detailed in Appendix~\ref{sec:BS_radial_hierarchy}, we find that the EH already lies slightly outside the AH on the initial cut. The EH area grows smoothly ahead of the stepwise increase in the AH area. As the black hole settles down, the two area radii approach the same value, slightly larger than $2\cM$. During this growth, the AH alternately stretches and contracts, as seen in the meridional sections of Fig.~\ref{fig:equal_ah_cuts}. The final AH appears slightly nonspherical in Bondi coordinates. However, it is intrinsically round within numerical precision, as its Gaussian curvature $K_{\mathrm{G}}=\tfrac{1}{2}\mathcal{R}[\gamma]$ satisfies $\max_{\theta,\phi}\lvert K_{\mathrm{G}}-R_{\mathcal{A}}^{-2}\rvert<6\times10^{-11}\cM^{-2}$. This deformation indicates that the passage of gravitational wave leaves a permanent imprint on the horizon on top of the overall increase in area.

\subsection{Memory on the horizons and at null infinity}

\begin{figure}[t]
 \centering
 \includegraphics[width=\linewidth]{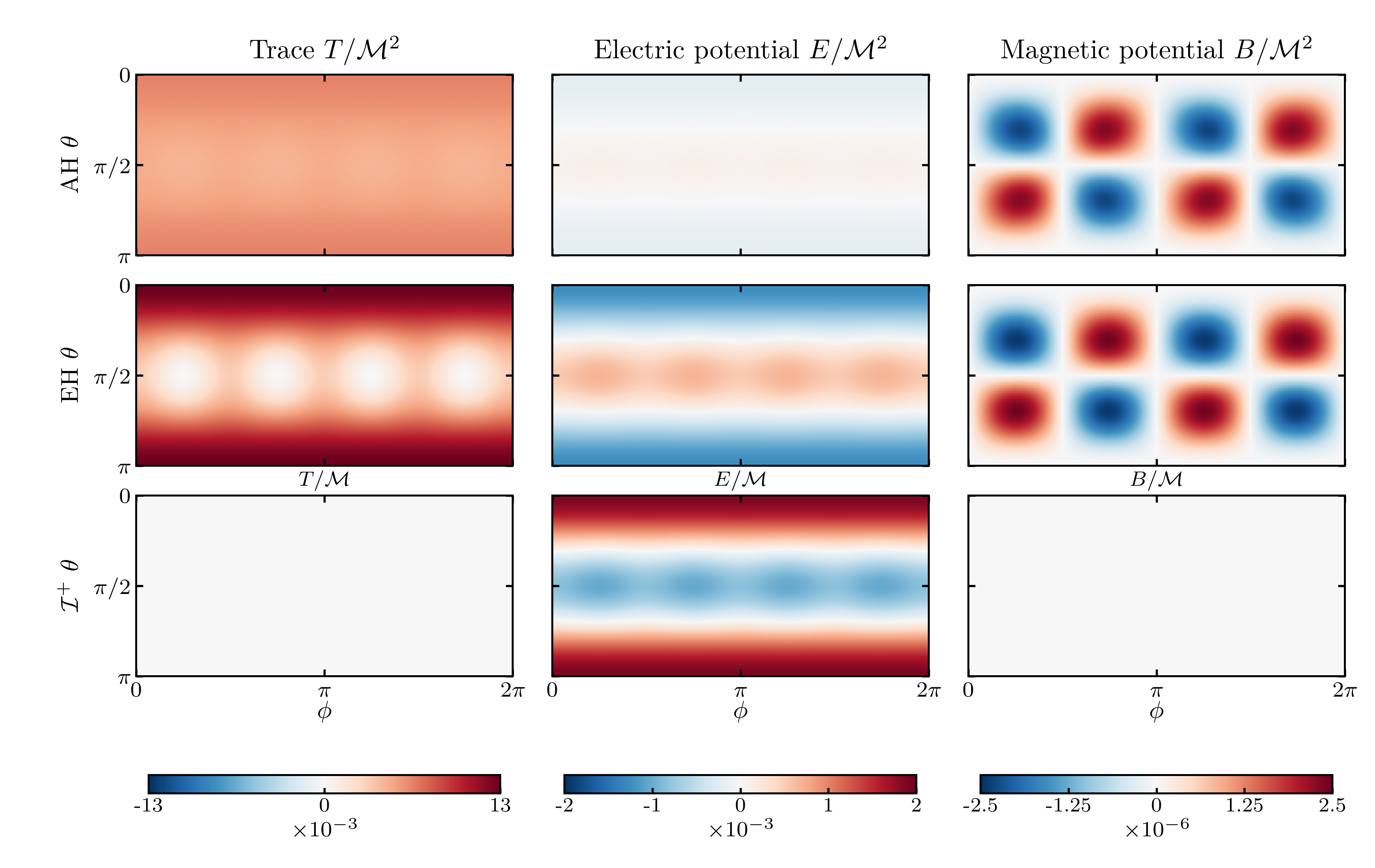}
 \caption{Decomposition of the memory tensor [Eq.~\eqref{eq:initial_frame_strain}] on the AH, the EH,
 and $\scri^+$ for $A=0.80$.}
 \label{fig:equal_memory}
\end{figure}

To quantify the imprint of the $A=0.80$ packet, we compute the memory tensor separately on the AH, the EH, and $\scri^+$ using Eqs.~\eqref{eq:horizon_endpoint_memory}, \eqref{eq:scri_endpoint_memory}, and~\eqref{eq:initial_frame_strain}. The results are illustrated in Fig.~\ref{fig:equal_memory}. The trace $T$ is dominated by the monopole on both horizons and vanishes identically at $\scri^+$. On all three boundaries, the axisymmetric quadrupole dominates the electric potential $E$. The dimensionless coefficients $E_{20}/\cM^2$ on the EH and $E_{20}/\cM$ at $\scri^+$ have comparable magnitudes but opposite signs. The same mode is considerably weaker on the AH.

During the scattering, the Bondi shear at $\scri^+$ develops a magnetic component that decays to zero as the spacetime settles down. Since $C_{AB}(0)=0$ and the shear in a stationary vacuum region is purely electric~\cite{Winicour:2014ska,Flanagan:2015pxa}, no permanent magnetic memory remains at $\scri^+$. Both horizons, however, retain magnetic memory. Remarkably, the magnetic potentials on the AH and the EH have nearly identical angular patterns and comparable amplitudes despite the marked difference in their electric amplitudes.

In earlier linearized studies of a supertranslating shock wave on a Schwarzschild background, the trace-free change in the horizon metric was purely electric~\cite{Hawking:2016sgy,Donnay:2018ckb}. Recently, it was shown that the orbital angular momentum of a particle plunging into a Schwarzschild black hole sources magnetic memory on the EH at linear order~\cite{Cipriani:2026nwh}. However, in our case, magnetic horizon memory arises from the incident gravitational wave that carries no net angular momentum and contains only the electric $(\ell,m)=(2,\pm2)$ modes. The magnetic memory on both horizons is dominated by the $B_{3,\pm2}$ modes.

\begin{figure}[t]
 \centering
 \includegraphics[width=\linewidth]{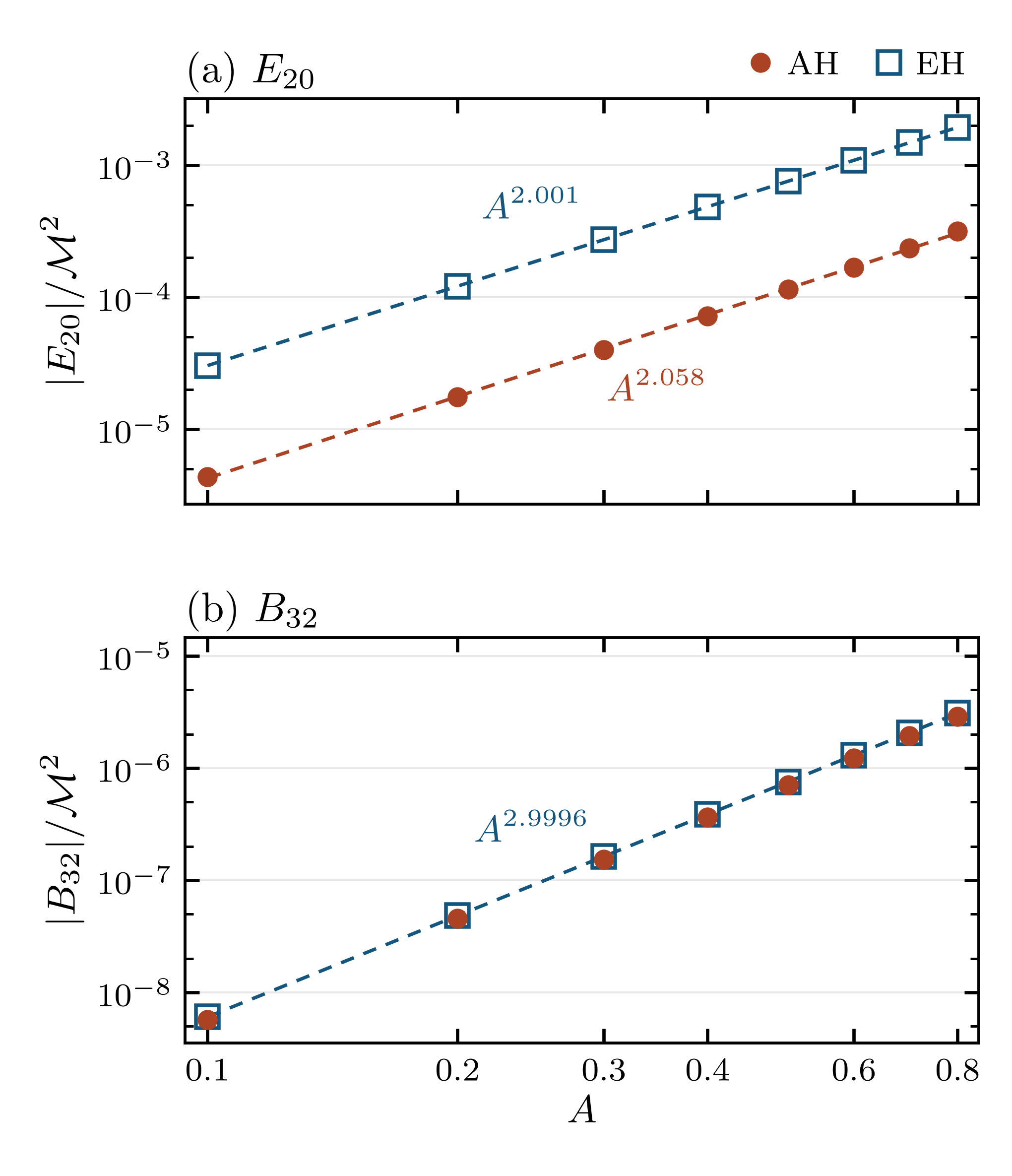}
 \caption{Horizon memory as a function of the incident amplitude $A$. Dashed lines show the power-law fits for both horizons in (a) and for the EH alone in (b).}
 \label{fig:equal_scaling}
\end{figure}

On the spherically symmetric Schwarzschild background, different $(\ell,m)$ modes decouple at linear order~\cite{GravitationalPerturbationsSchwarzschild2005a}. Neither $B_{3,\pm2}$ nor $E_{20}$ can therefore arise at this order. The magnetic octupole that persists on both horizons thus provides direct evidence of horizon memory generated by the nonlinear dynamics of the Einstein equations. To characterize the nonlinear response of the two horizons, we vary the incident amplitude $A$ from $0.10$ to $0.80$ while keeping the packet shape fixed. Power-law fits to the data in Fig.~\ref{fig:equal_scaling} over the full amplitude range yield
\begin{equation*}
 \begin{aligned}
 \lvert E_{20}^{\mathrm{AH}}\rvert &\propto A^{2.058}, \qquad
 \lvert B_{32}^{\mathrm{AH}}\rvert &\propto A^{2.9973}, \\
 \lvert E_{20}^{\mathrm{EH}}\rvert &\propto A^{2.001}, \qquad
 \lvert B_{32}^{\mathrm{EH}}\rvert &\propto A^{2.9996}.
 \end{aligned}
\end{equation*}
On both horizons, the fits indicate that the incident wave drives a quadratic response in $E_{20}$ and a cubic response in $B_{32}$. The magnetic octupole is thus suppressed by one additional power of the wave amplitude compared to the electric quadrupole.

Fig.~\ref{fig:equal_scaling}(b) also shows that the magnetic octupole has nearly the same amplitude on both horizons. The ratio $\lvert B_{32}^{\mathrm{AH}}\rvert/\lvert B_{32}^{\mathrm{EH}}\rvert$ remains close to $0.94$ throughout the scan. For a perturbed Schwarzschild black hole, the AH and EH coincide at first order but generally differ in location at second order~\cite{Bonetto:2022Deformed}. Nevertheless, their coincidence at linear order alone cannot explain why the cubic magnetic responses are so close.

\subsection{Schwarzschild to Kerr scattering}

An infinitesimal change in the spin of a Schwarzschild black hole is an odd-parity $\ell=1$ perturbation~\cite{GravitationalPerturbationsSchwarzschild2005a}. Our initial wave packet \eqref{eq:init_data_J} has no such perturbation, and linear evolution preserves the multipole order of the incident quadrupole. The wave can therefore only spin up the black hole through nonlinear interactions. The leading flux of angular momentum across the horizon is quadratic in the first order gravitational perturbation~\cite{Poisson:2004absorption}, so the spin acquired by the black hole is at least second order in $A$.

\begin{figure}[t]
 \centering
 \includegraphics[width=\linewidth]{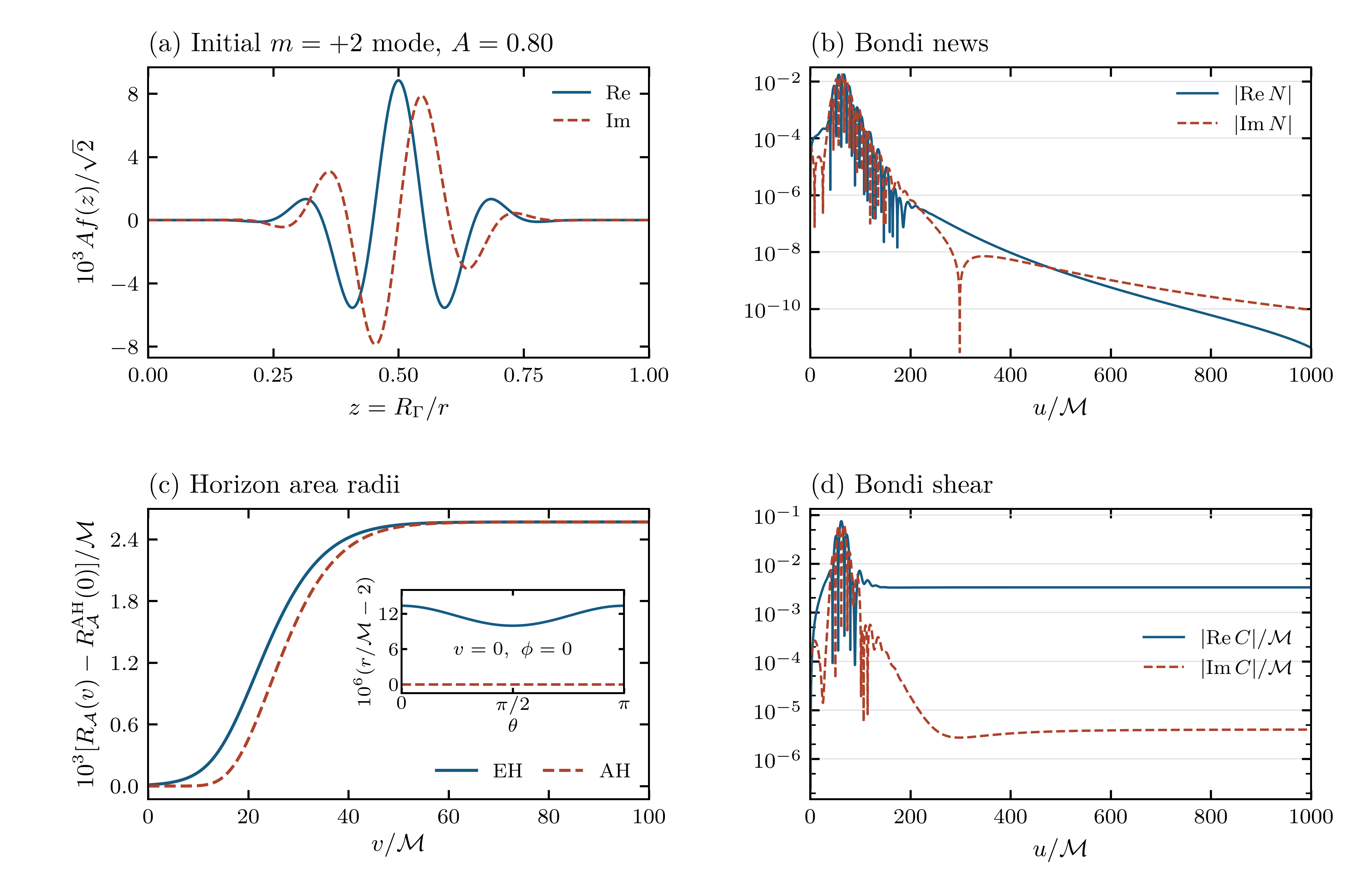}
 \caption{Scattering of the rotating packet with $A=0.80$. (a) Real and imaginary parts of the initial $m=+2$ radial profile. The $m=-2$ profile is its complex conjugate. (b) and (d) show the absolute values of the real and imaginary parts of the Bondi news and shear at $(\theta,\phi)=(\pi/4,0)$, respectively. (c) shows the horizon area radii, with the initial coordinate radii in the inset as in Fig.~\ref{fig:equal_scattering}(c).}
 \label{fig:rotating_scattering}
\end{figure}

To allow a net transfer of angular momentum, we replace the common real profile of the $m=\pm2$ modes by $f(z)$ and $\bar{f}(z)$, respectively, keeping their amplitudes equal. The two modes now carry angular momentum in the same direction. We show the Bondi news, shear and the horizon evolution for $A=0.80$ in Fig.~\ref{fig:rotating_scattering}.

\begin{figure}[t]
 \centering
 \includegraphics[width=\linewidth]{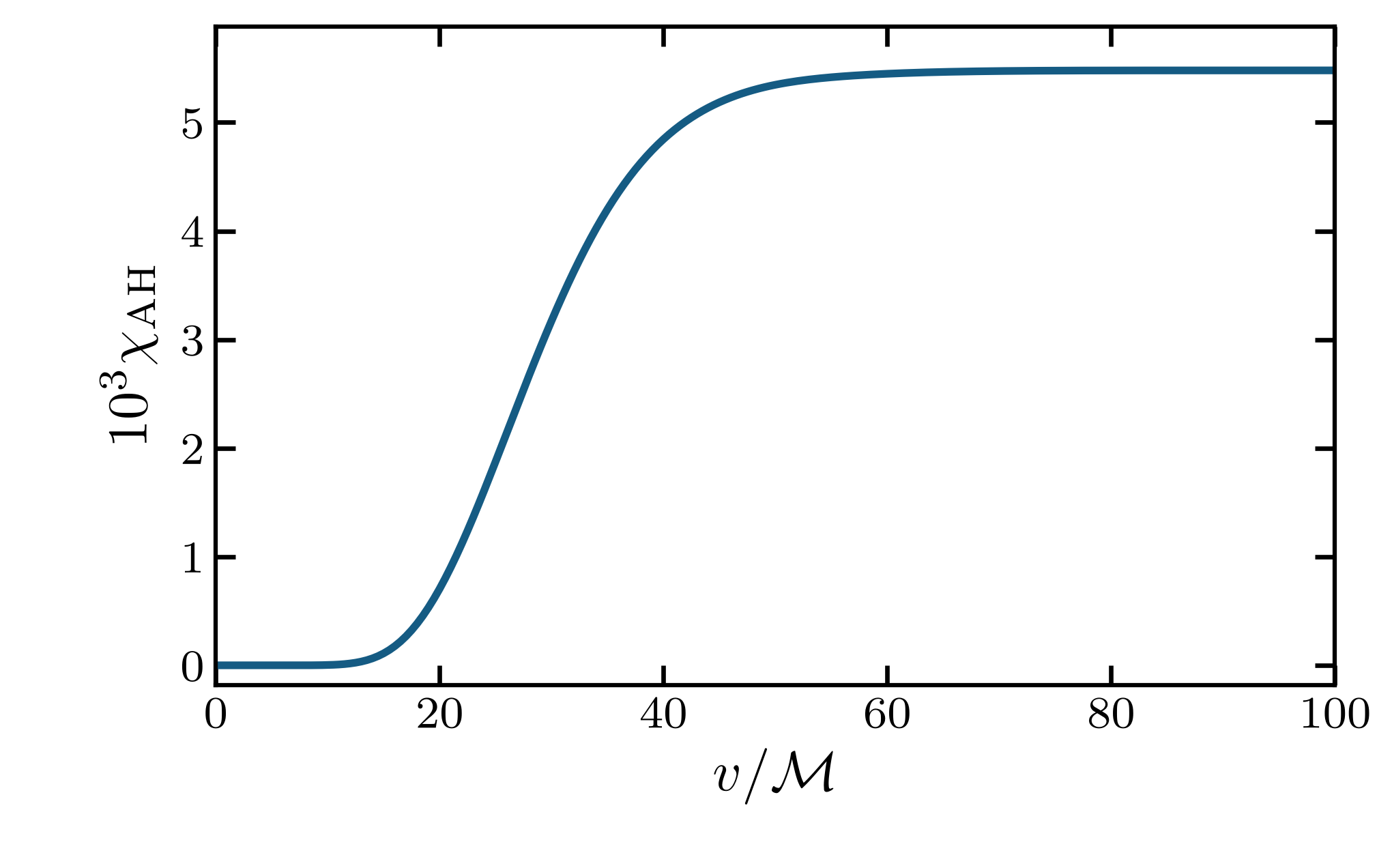}
 \caption{Spin acquired by the initially Schwarzschild black hole during scattering of the $A=0.80$ rotating wave packet. By $v=1000\cM$, the black hole has settled into its final state. We show only the first $100\cM$ to highlight the period of most rapid spin-up.}
 \label{fig:rotating_spin}
\end{figure}

On each AH cut $S_v$, we compute the quasilocal angular momentum~\cite{Booth:2005Horizon,Gourgoulhon:2005dns}
\begin{equation}
 \mathcal{J}_{\mathrm{AH}}
 =-\frac{1}{8\pi}\int_{S_v}\Omega_A\varphi^A\,\dd\mathcal{A},
 \quad \Omega_A=-k_\mu\nabla_A\ell^\mu ,
 \label{eq:ah_angular_momentum}
\end{equation}
where $\Omega_A$ is the normal connection on $S_v$. We choose $\varphi$ to generate rotations at fixed $\theta$ with period $2\pi$ that preserve the area element $\dd\mathcal{A}=r_{\mathrm{AH}}^2\sin\theta\,\dd\theta\,\dd\phi$. This gives $\varphi=(\langle r_{\mathrm{AH}}^2\rangle_\phi/r_{\mathrm{AH}}^2) \partial_\phi$~\cite{Racz:2025Axial}, where $\langle\cdot\rangle_\phi$ denotes the azimuthal average at fixed $v$ and $\theta$. The black hole absorbs about half of the incident energy and $38\%$ of the incident angular momentum as summarized in Table~\ref{tab:packet_parameters}. Its dimensionless spin $\chi_{\mathrm{AH}}=\mathcal{J}_{\mathrm{AH}}/M_{\mathrm{AH}}^2$ rises from zero to $5.48\times10^{-3}$, with most of the increase occurring between $v=10\cM$ and $50\cM$ as illustrated in Fig.~\ref{fig:rotating_spin}.

\begin{figure}[t]
 \centering
 \includegraphics[width=\linewidth]{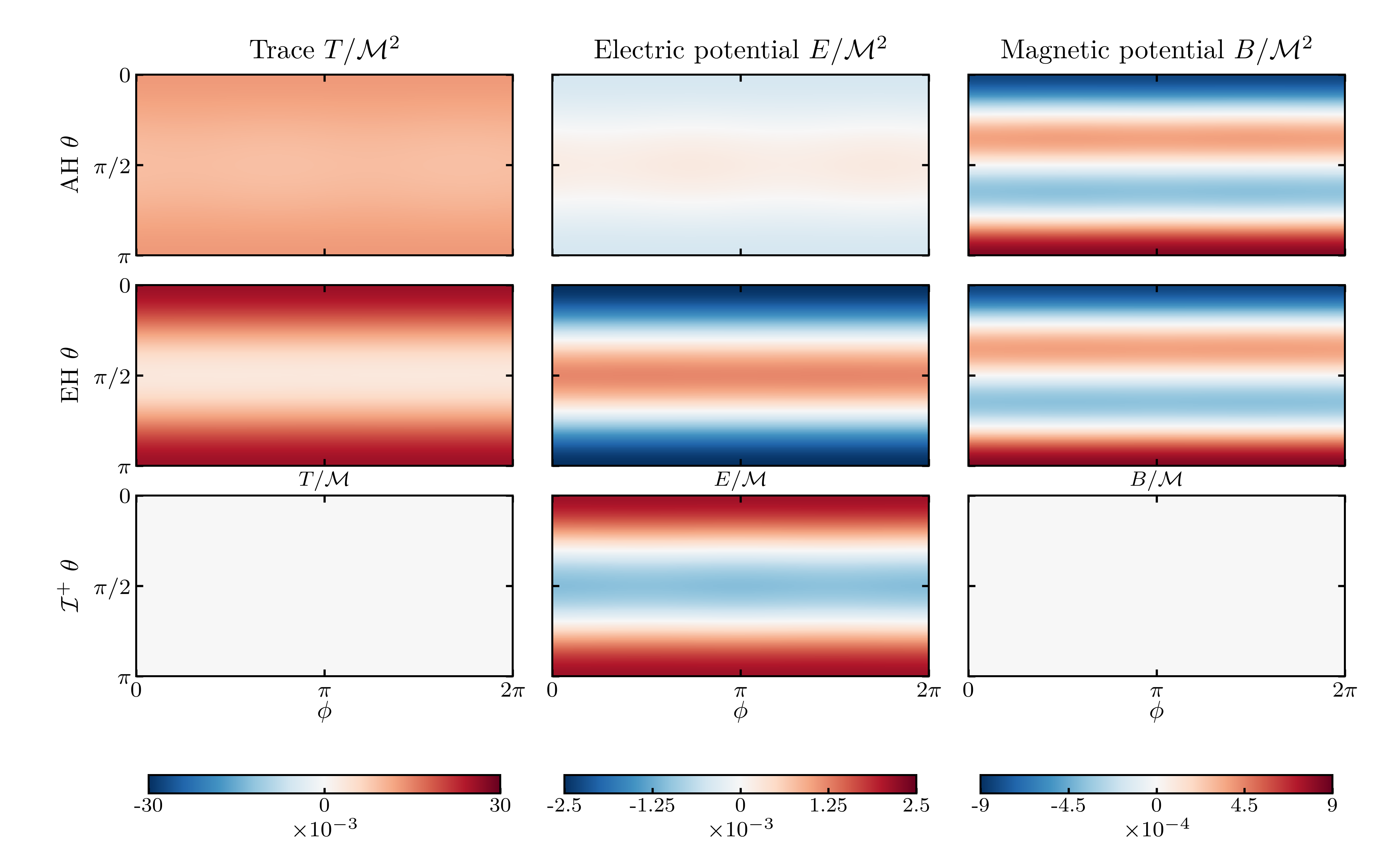}
 \caption{Decomposition of the memory tensor [Eq.~\eqref{eq:initial_frame_strain}] on the AH, the EH, and $\scri^+$ for Schwarzschild-to-Kerr scattering with $A=0.80$.}
 \label{fig:rotating_memory}
\end{figure}

Similar to the nonrotating case, the monopole dominates the trace part of the memory on both horizons, and $E_{20}$ dominates the electric potential on all three boundaries as illustrated in Fig.~\ref{fig:rotating_memory}. The most striking difference comparing to Fig.~\ref{fig:equal_memory} is the angular pattern of the magnetic memory. When the wave packet spins up the black hole, the axisymmetric octupole $B_{30}$ replaces $B_{3,\pm2}$ and becomes the dominant magnetic mode on both horizons, with $\lvert B_{30}\rvert/\cM^2\simeq 1.10\times10^{-3}$ on each cases.

For the rotating packets with $A=0.20,\,0.40,\,0.80$, power-law fits give $\lvert B_{30}\rvert\propto A^{1.9993}$ on both horizons. The weaker $\lvert B_{32}\rvert$ retains its approximately cubic scaling, with fitted exponents of $3.014$ on the AH and $2.998$ on the EH.

The nonzero late-time value of $\lvert\operatorname{Im}C\rvert$ in Fig.~\ref{fig:rotating_scattering}(d) arises predominantly from the electric modes $E_{2,\pm2}$ and is consistent with the absence of permanent magnetic memory at $\scri^+$. We verified that a BMS supertranslation~\cite{Flanagan:2024BMS} removes the late-time Bondi shear at $\scri^+$, as expected for the Kerr frame with the same mass and angular momentum. The Kerr solution in the BS gauge is detailed in Appendix~\ref{sec:kerr_bs}.

\section{Conclusions}

In this work, we have developed and applied the characteristic-characteristic evolution scheme to simultaneously investigate gravitational memory at the apparent horizon, event horizon, and null infinity during the fully nonlinear scattering of quadrupolar wave packets by a Schwarzschild black hole. Our results reveal magnetic memory at both horizons, dominated by the octupole mode, even when the incident wave packets contain only electric modes and carry no net angular momentum, while the memory at null infinity remains purely electric. We further find that the leading-order amplitude dependence of magnetic horizon memory changes from cubic to quadratic when the incident radiation carries net angular momentum and spins up the black hole. These findings pinpoint the rich nonlinear structure of horizon memory.

\section*{Acknowledgments} The authors would like to thank Laura Donnay and Carlo Heissenberg for useful correspondences. J.D. would like to thank Jiuling Wang for helpful discussions. This work is supported in part by the National Natural Science Foundation of China (NSFC) under Grants No.~12361141825, No.~12375058, No.~12575047, No.~12475059, and, No.~11935009. P.M. is also supported in part by Tianjin University Self-Innovation Fund Extreme Basic Research Project Grant No. 2025XJ21-0007. We acknowledge the use of ChatGPT to assist with programming, drafting and proofreading this paper. The ideas remain the authors' own, and the authors take full responsibility for the scientific content of this manuscript.

\appendix

\section{Bondi-Sachs hierarchy and decoupling of the evolution equation for \texorpdfstring{$\partial_{\tau}J$}{dJ}}
\label{sec:BS_radial_hierarchy}

We use the Bondi--Sachs metric in Eq.~\eqref{eq:bs_metric} on both
null patches. In spherical coordinates $x^A=(\theta,\phi)$, we
choose the unit-sphere dyad
\begin{equation}
 q^A=(-1,-\mathrm{i}\csc\theta),
 \qquad q_{AB}q^A\bar{q}^B=2.
 \label{eq:em_sphere_dyad}
\end{equation}

We define $J=\tfrac{1}{2}q^Aq^Bh_{AB}$, $K=\sqrt{1+J\bar{J}}$. On each null hypersurface the field equations
form a radial hierarchy,
\begin{align}
 \partial_{r}\beta &= S_\beta[J],
 \label{eq:em_beta_hypersurface}\\
 \partial_{r}(rQ_A) &= S_{Q_A}[\epsilon,J,\beta],
 \label{eq:em_Q_hypersurface}\\
 \partial_{r}U^A &= S_U^A[J,\beta,Q_B],
 \label{eq:em_U_hypersurface}\\
 \partial_{r}V &= S_V[\epsilon,J,\beta,Q_A,U^A],
 \label{eq:em_V_hypersurface}\\
 \partial_{r}(r\partial_\tau J)
   -rJK &\operatorname{Re}\!\left[
 \partial_{r}\!\left(\bar{J}K^{-1}\right)\partial_\tau J\right]\notag\\
   & = S_J[\epsilon,J,\beta,Q_A,U^A,V],
 \label{eq:em_J_evolution}.
\end{align}
The supplementary equations are
\begin{equation}
 \mathcal{C}_a:=r^2e^{2\beta}(R^r{}_{a}-8\pi T^r{}_{a})=0,
 \quad a=\tau,A .
 \label{eq:em_supplementary_equations}
\end{equation}
When the main field equations hold and stress-energy is conserved,
the contracted Bianchi identity gives
\begin{align}
 \partial_r\mathcal{C}_A&=0,\notag\\
 \partial_r\mathcal{C}_\tau
 &=-\frac{\epsilon}{r^2}D_A\!\left(
 e^{2\beta}h^{AB}\mathcal{C}_B\right).
 \label{eq:supplementary_radial_propagation}
\end{align}
Thus imposing the supplementary equations on one cut of each null
hypersurface suffices to enforce them along its radial generators.

To decouple Eq.~\eqref{eq:em_J_evolution}, we introduce the
real-linear map $\mathcal{F}$ and its inverse. For a complex
argument $\mathcal{X}$, they act as
\begin{align}
 \mathcal{F}[\mathcal{X}]
 &:=\mathcal{X}+\frac{J}{K+1}\operatorname{Re}(\bar{J}\mathcal{X}),
 \label{eq:em_M_map}\\
 \mathcal{F}^{-1}[\mathcal{X}]
 &:=\mathcal{X}-\frac{J}{K(K+1)}\operatorname{Re}(\bar{J}\mathcal{X}).
 \label{eq:em_M_inverse_map}
\end{align}
Applying the inverse to the evolution variable and its source, we define
\begin{equation}
 \Pi:=r\mathcal{F}^{-1}[\partial_{\tau}J],\qquad
 \Sigma:=\mathcal{F}^{-1}[S_J].
 \label{eq:em_J_decoupling_variables}
\end{equation}
The resulting equation $\partial_r\Pi+\ii\omega_r\Pi=\Sigma$
has the integrating factor $e^{\ii\vartheta}$, where
\begin{equation}
 \partial_r\vartheta=\omega_r
 :=\frac{\operatorname{Im}(\bar{J}\partial_r J)}{K+1}.
 \label{eq:em_radial_phase}
\end{equation}
We integrate
\begin{equation}
 \partial_r\left(e^{\ii\vartheta}\Pi\right)=e^{\ii\vartheta}\Sigma
 \label{eq:em_Pi_radial_equation}
\end{equation}
along each radial generator and recover
\begin{equation}
 \partial_{\tau}J=\frac{1}{r}\mathcal{F}[\Pi]
 =\frac{1}{r}\left[
 \Pi+\frac{J}{K+1}\operatorname{Re}(\bar{J}\Pi)\right].
 \label{eq:em_Jtau_recovery}
\end{equation}

To locate the EH, we write $F=r-r_{\mathrm{EH}}(v,x^A)$.
On $F=0$, the null condition $g^{\mu\nu}\partial_\mu F\partial_\nu F=0$
and the ingoing metric~\eqref{eq:bs_metric} give
\begin{align}
 \partial_v r_{\mathrm{EH}}
 &=\frac{V}{2r}-U^A\partial_A r_{\mathrm{EH}}+\frac{e^{2\beta}}{2r^2}h^{AB}
 \partial_A r_{\mathrm{EH}}\,\partial_B r_{\mathrm{EH}},
 \label{eq:eh_backward_trace}
\end{align}
with all metric fields evaluated at $r=r_{\mathrm{EH}}$.

\section{Derivation of the matching conditions}
\label{sec:em_matching}
We evaluate Eq.~\eqref{eq:junction_conditions} in the common coordinates of Eq.~\eqref{eq:coord_match}. Pulling back the metric in Eq.~\eqref{eq:bs_metric} to $r=R_\Gamma$ gives the induced line element on either side,
\begin{align}
 \left.\mathrm{d}s^2\right|_\Gamma
   ={}&-\frac{V}{R_\Gamma}e^{2\beta}\,\mathrm{d}t^2\notag\\
   &+R_\Gamma^2h_{AB}(\mathrm{d}x^A-U^A\mathrm{d}t)
                   (\mathrm{d}x^B-U^B\mathrm{d}t).
 \label{eq:em_junction_line_element}
\end{align}
The angular, mixed, and temporal components successively fix the common angular metric, shift, and lapse in Eq.~\eqref{eq:em_junction_lapse}.
Since $\Gamma$ is timelike, $V>0$ on both sides and the common lapse is $\alpha=e^\beta\sqrt{V/R_\Gamma}$. Its continuity gives Eq.~\eqref{eq:beta_matching}. On $\Gamma$, the outward unit normal $n$ and the unit timelike tangent
$T$ orthogonal to the constant $t$ two spheres are
\begin{equation}
 n=\epsilon T+\frac{V}{\alpha R_\Gamma}\partial_r,\quad
 T=\alpha^{-1}(\partial_t+U^A\partial_A).
 \label{eq:em_tube_normal}
\end{equation}
The extrinsic curvature components on the worldtube are
\begin{align}
 \mathcal K_{AB}
   &=\frac{\epsilon R_\Gamma^2}{2\alpha}
       \bigl(\partial_t h_{AB}+(\mathcal L_U h)_{AB}\bigr)\notag\\
   &\quad+\frac{V}{2\alpha R_\Gamma}
      \left.\partial_r(r^2h_{AB})\right|_\Gamma ,
 \label{eq:em_angular_extrinsic_curvature}\\
 h^{AB}\mathcal K_{AB}&=\frac{1}{\alpha}
       \left(2V+\epsilon R_\Gamma^2D_AU^A\right),
 \label{eq:em_curvature_trace}\\
 \mathcal K_{TA}
       &=\frac{\epsilon}{2}D_A\log\frac{V}{R_\Gamma}
          -\frac{Q_A}{2R_\Gamma},
 \label{eq:em_curvature_mixed}\\
 \mathcal K_{TT}
       &=\frac{\epsilon}{2\alpha}(\partial_t+U^AD_A)
          \left(\log\frac{V}{R_\Gamma}-2\beta\right)\notag\\
       &\quad-\frac{1}{2\alpha}
          \left.\partial_r\!\left(\frac{V}{r}\right)\right|_\Gamma
          -\frac{V}{\alpha R_\Gamma}\left.\partial_r\beta\right|_\Gamma .
 \label{eq:em_curvature_temporal}
\end{align}
Matching the angular trace and mixed components in
Eqs.~\eqref{eq:em_curvature_trace} and \eqref{eq:em_curvature_mixed}
gives Eqs.~\eqref{eq:V_matching} and \eqref{eq:Q_matching}, respectively.
Since $\det h_{AB}=\det q_{AB}$, both $\partial_t h_{AB}$ and
$\partial_r h_{AB}$ are trace-free with respect to $h_{AB}$.
Taking the trace-free part of $[\mathcal{K}_{AB}]=0$ in Eq.~\eqref{eq:em_angular_extrinsic_curvature} thus yields Eq.~\eqref{eq:hdot_at_Gamma}. Its projection
$\partial_t J=\tfrac{1}{2}q^Aq^B\partial_t h_{AB}$ supplies the worldtube data for Eq.~\eqref{eq:em_J_evolution}.

The normal Einstein constraint fixes the remaining extrinsic-curvature jump. With the outward spacelike normals, the contracted Gauss equation is
$2G_{\mu\nu}n^\mu n^\nu
=\mathcal K^2-\mathcal K_{ab}\mathcal K^{ab}-\mathcal R^{(3)}$, where $\mathcal K$ is the worldtube trace and $\mathcal R^{(3)}$ is the intrinsic worldtube Ricci scalar. Once the induced metric, $\mathcal K_{AB}$, and $\mathcal K_{TA}$ match, its jump is
$[G_{\mu\nu}n^\mu n^\nu]=-\gamma^{AB}\mathcal K_{AB}
[\mathcal K_{TT}]$. By \eqref{eq:em_curvature_trace} and \eqref{eq:V_matching}, the common cut trace is
$(V_{\mathrm{in}}+V_{\mathrm{out}})/(\alpha R_\Gamma^2)>0$. The vacuum normal constraint thus gives $[\mathcal K_{TT}]=0$. The common lapse and shift then give $[\mathcal K_{tt}]=0$.

The supplementary equations can be written on either side of $\Gamma$. On the ingoing patch, for example, Eq.~\eqref{eq:em_supplementary_equations} gives
\begin{align}
 &\frac{R_\Gamma}{2}\partial_t Q_A^{\mathrm{in}}-R_\Gamma^2D_A\partial_t\beta_{\mathrm{in}}\notag\\
 &\quad+S_A[J,\beta,Q_B,U^B,V,\partial_t J]=0,
 \label{eq:em_tube_angular_constraint}\\
 &-\partial_t V_{\mathrm{in}}+2V_{\mathrm{out}}\partial_t\beta_{\mathrm{in}}
-R_\Gamma^2D_A\partial_t U^A\notag\\
 &\quad+S_T[J,\beta,Q_B,U^B,V,\partial_t J]=0.\label{eq:em_tube_energy_constraint}
\end{align}
The arguments of $S_A$ and $S_T$ are evaluated on the ingoing patch of the worldtube.

The flux condition in Eq.~\eqref{eq:junction_conditions} is trivially satisfied in vacuum. For a  minimally coupled massless scalar field $\psi$, for example, it follows from the matching conditions
\begin{equation}
 [\psi]=0,\quad
 [n^\mu\nabla_\mu\psi]=0.
 \label{eq:em_junction_scalar_normal}
\end{equation}

\section{Boundary conditions and asymptotic behavior from the matching}
\label{sec:em_outgoing_bondi_gauge}

Throughout this appendix we consider the vacuum Einstein equations in the outgoing patch $(\tau,\epsilon)=(u,-1)$ and assume smooth expansions in $1/r$ at fixed $(u,x^A)$ without logarithms. In our evolutions we choose an inertial Bondi frame at $\scri^+$, with $h_{AB}\to q_{AB}$, $\beta_\infty=0$, and $U_\infty^A=0$.
The radial equations then give
\begin{align}
 h_{AB}&=q_{AB}+\frac{C_{AB}}{r}
         +\frac{C^{CD}C_{CD}}{4r^2}q_{AB}+O(r^{-3}),
 \label{eq:em_bondi_h}\\
 J&=\frac{C}{r}+O(r^{-3}),
 \label{eq:em_bondi_J}\\
 K&=1+\frac{C\bar{C}}{2r^2}+O(r^{-4}),
 \label{eq:em_bondi_K}\\
 \beta&=-\frac{C\bar{C}}{16r^2}+O(r^{-4}),
 \label{eq:em_bondi_beta}\\
 Q_A&=D^BC_{AB}+\frac{6L_A}{r}+O(r^{-2}),
 \label{eq:em_bondi_Q}\\
 U^A&=-\frac{D_BC^{AB}}{2r^2}+O(r^{-3}),
 \label{eq:em_bondi_U}\\
 V&=r-2M+O(r^{-1}).
 \label{eq:em_bondi_V}
\end{align}
Here $C_{AB}$ is trace-free with respect to $q_{AB}$,
$C=\tfrac{1}{2}q^Aq^BC_{AB}$, and $M$ and $L_A$ are the mass and
angular-momentum aspects, respectively. All expansion coefficients
depend on $u$ and the angles.

We impose the supplementary equations at $\scri^+$ to evolve $M$
and $L^A=q^{AB}L_B$. Since $q_{AB}$ is independent of $u$, raising
the index commutes with $\partial_u$. With $N_{AB}=\partial_u C_{AB}$,
the evolution equations are
\begin{align}
 \partial_u M
   &=\frac{1}{4}D_AD_BN^{AB}-\frac{1}{8}N_{AB}N^{AB},
 \label{eq:em_bondi_M_evolution}\\
 \partial_u L^A
   &=\frac{1}{3}D^AM-\frac{1}{12}D^E\!\left(
       D_ED^FC^A{}_{F}-D^AD^FC_{EF}\right)\notag\\
   &\quad+\frac{1}{48}D^A(C_{EF}N^{EF})
      -\frac{1}{6}D_C(C^{CF}N_F{}^A)
      \notag\\
   &\quad+\frac{1}{12}C^{EF}D^AN_{EF}.
 \label{eq:em_bondi_L_evolution}
\end{align}

Alternatively, one impose boundary conditions on the matching worldtube
$\Gamma$. For example, when compatible with the areal gauge, one
may hold the common lapse and shift fixed in time,
\begin{equation}
 \partial_t\alpha=0,\qquad
 \left.\partial_t U^A\right|_\Gamma=0.
\end{equation}
In particular, if $U^A|_\Gamma=0$, Eqs.~\eqref{eq:V_matching}
and \eqref{eq:beta_matching} give $V_{\mathrm{out}}=V_{\mathrm{in}}$
and $\beta_{\mathrm{out}}=\beta_{\mathrm{in}}$ on $\Gamma$.
The shift at infinity can then be nonzero, since
\begin{equation}
 U_\infty^A-U^A|_\Gamma
 =\int_{R_\Gamma}^{\infty}\frac{e^{2\beta}}{r^3}h^{AB}Q_B\,\dd r .
 \label{eq:shift_tube_to_scri}
\end{equation}

We therefore leave the limits $H_{AB}$, $\beta_\infty$, and
$U_\infty^A$ of $h_{AB}$, $\beta$, and $U^A$ at $\scri^+$ unspecified.
In this general expansion we use $H_{AB}$ to raise angular
indices and denote its covariant derivative and Ricci scalar by
$\mathcal{D}_A$ and $\mathcal{R}[H]$. The area gauge fixes
$\det{H_{AB}}=\det{q_{AB}}$. The radial equations then give
\begin{align}
 h_{AB}&=H_{AB}+\frac{C_{AB}}{r}
 +\frac{C_{CD}C^{CD}}{4r^2}H_{AB}+O(r^{-3}),
 \label{eq:general_bondi_h}\\
 \beta&=\beta_\infty-\frac{C_{AB}C^{AB}}{32r^2}+O(r^{-4}),
 \label{eq:general_bondi_beta}\\
 Q_A&=-2r\mathcal{D}_A\beta_\infty+\mathcal{D}^B C_{AB}
 +\frac{6L_A}{r}+O(r^{-2}),
 \label{eq:general_bondi_Q}\\
 U^A&=U_\infty^A+\frac{\mathcal{D}^A(e^{2\beta_\infty})}{r}
 \notag\\
 &\quad-\frac{e^{2\beta_\infty}}{2r^2}
 \left(\mathcal{D}_B C^{AB}+2C^{AB}\mathcal{D}_B\beta_\infty\right)
 \notag\\
 &\quad+\frac{U_3^A}{r^3}+O(r^{-4}),
 \label{eq:general_bondi_U}\\
 V&=r^2\mathcal{D}_A U_\infty^A
 +r\left[\frac{e^{2\beta_\infty}}{2}\mathcal{R}[H]
 +\mathcal{D}^2(e^{2\beta_\infty})\right]
 \notag\\
 &\quad-2M+O(r^{-1}),
 \label{eq:general_bondi_V}
\end{align}
where $H^{AB}C_{AB}=0$ and
\begin{align}
 U_3^A&=-\frac{e^{2\beta_\infty}}{3}
 \bigg[6L^A-C^{AB}\mathcal{D}^C C_{BC}\notag\\
 &\qquad-\frac{3}{8}C_{CD}C^{CD}\mathcal{D}^A\beta_\infty\bigg].
 \label{eq:general_bondi_U3}
\end{align}
The expansions of $J$ and $K$ follow by contracting
Eq.~\eqref{eq:general_bondi_h} with the fixed unit-sphere dyad of
Eq.~\eqref{eq:em_sphere_dyad}. In particular,
$J=\tfrac{1}{2}q^Aq^B H_{AB}+O(r^{-1})$ and
$K=\tfrac{1}{2}q^{AB}H_{AB}+O(r^{-1})$.
The coefficients $M$ and $L_A$ are integration functions in the chosen frame.
An angular gradient of $\beta_\infty$ produces an $O(r)$ term in
$Q_A$ and an $O(r^{-1})$ correction to $U_\infty^A$, while a
nonzero divergence of $U_\infty^A$ produces an $O(r^2)$ term in $V$.

The leading angular metric $H_{AB}$ and the shift $U_\infty^A$
cannot be prescribed independently. At order $r$, the trace-free
angular Einstein equation requires
$(\partial_u+\mathcal{L}_{U_\infty})H_{AB}$ to be proportional to
$H_{AB}$. Taking the trace and using $H^{AB}\partial_u H_{AB}=0$
gives
\begin{equation}
 \partial_u H_{AB}
 =-\mathcal{L}_{U_\infty}H_{AB}
 +(\mathcal{D}_C U_\infty^C)H_{AB}.
 \label{eq:general_bondi_leading_angular}
\end{equation}
For a general shift $U_\infty^A$, one must therefore evolve $H_{AB}$
from its value on the initial cut. The choice $H_{AB}=q_{AB}$ can
be maintained only if $U_\infty^A$ is a conformal Killing field of
the unit sphere at each $u$.

With the lapse and shift held fixed on $\Gamma$, one can use the
supplementary equations there to evolve the remaining boundary data.
The lapse condition gives
$\partial_t V_{\mathrm{in}}=-2V_{\mathrm{in}}\partial_t\beta_{\mathrm{in}}$.
Equation~\eqref{eq:em_tube_energy_constraint} then determines
$\partial_t\beta_{\mathrm{in}}$, and
Eq.~\eqref{eq:em_tube_angular_constraint} gives $\partial_t Q_A^{\mathrm{in}}$.
The matching conditions supply the corresponding outgoing data.
By Eq.~\eqref{eq:supplementary_radial_propagation}, the constraints
propagate along the null generators, so no independent supplementary
data are needed at $\scri^+$.

\section{Kerr geometry in Bondi-Sachs coordinates}
\label{sec:kerr_bs}

We use the quasi-spherical null foliation of Pretorius and
Israel~\cite{QuasisphericalLightCones1998} and the areal coordinate
of Bishop and Venter~\cite{KerrMetricBondiSachs2006}. At each
Bondi-Sachs grid point we first recover the corresponding
Boyer-Lindquist (BL) coordinates. Stationarity and axisymmetry reduce the inversion to finding $(r_{\mathrm{BL}},\theta_{\mathrm{BL}})$
for prescribed $(r_{\mathrm{BS}},\theta_{\mathrm{BS}})$.
We then evaluate the inverse Kerr metric at that point and transform
its components using the coordinate Jacobian,
\begin{equation}
 g_{\mathrm{BS}}^{ab}
 =\frac{\partial x_{\mathrm{BS}}^a}{\partial x_{\mathrm{BL}}^\mu}
  \frac{\partial x_{\mathrm{BS}}^b}{\partial x_{\mathrm{BL}}^\nu}
  g_{\mathrm{BL}}^{\mu\nu}.
 \label{eq:kerr_metric_map}
\end{equation}

For a Kerr black hole of mass $\cM$ and specific angular momentum
$a\ne0$, let $\Delta_{\mathrm{K}}(s)=s^2-2\cM s+a^2$.
The asymptotic polar angle $\theta_{\mathrm{BS}}$ of each generator
fixes the separation parameter $\lambda=\sin^2\theta_{\mathrm{BS}}$.
Suppressing the dependence on $\lambda$, we define
\begin{align}
 \mathcal{P}(\alpha)&=|a|\sqrt{\lambda-\sin^2\alpha},\notag\\
 \mathcal{Q}(s)&=\sqrt{(s^2+a^2)^2-a^2\lambda\Delta_{\mathrm{K}}(s)}.
 \label{eq:kerr_separated_functions}
\end{align}
For $0<\theta_{\mathrm{BS}}<\pi/2$, the coordinate transformation is
\begin{align}
 \tau_{\mathrm{BS}}&=t_{\mathrm{BL}}+\epsilon\bar{r},
 \label{eq:kerr_null_time}\\
 \bar{r}&=\int^{r_{\mathrm{BL}}}
 \frac{s^2+a^2}{\Delta_{\mathrm{K}}(s)}\,\dd s
 -\int_{\theta_{\mathrm{BL}}}^{\theta_{\mathrm{BS}}}\mathcal{P}(\alpha)\,\dd\alpha
 \notag\\
 &\quad+\int_{r_{\mathrm{BL}}}^\infty
 \frac{a^2\lambda}{s^2+a^2+\mathcal{Q}(s)}\,\dd s ,
 \label{eq:kerr_optical_radius}\\
 I_{\mathcal{Q}}&\equiv\int_{r_{\mathrm{BL}}}^\infty\frac{\dd s}{\mathcal{Q}(s)}
 =\int_{\theta_{\mathrm{BL}}}^{\theta_{\mathrm{BS}}}
 \frac{\dd\alpha}{\mathcal{P}(\alpha)} ,
 \label{eq:kerr_polar_label}\\
 \phi_{\mathrm{BS}}&=\phi_{\mathrm{BL}}+\epsilon
 \int^{r_{\mathrm{BL}}}
 \frac{2\cM a s}{\Delta_{\mathrm{K}}(s)\mathcal{Q}(s)}\,\dd s ,
 \label{eq:kerr_azimuth}\\
 r_{\mathrm{BS}}^2&=\mathcal{Q}(r_{\mathrm{BL}})
 \frac{\sin\theta_{\mathrm{BL}}}{\sin\theta_{\mathrm{BS}}}
 \left(\frac{\partial\theta_{\mathrm{BL}}}{\partial\theta_{\mathrm{BS}}}
 \right)_{r_{\mathrm{BL}}}.
 \label{eq:kerr_areal_radius}
\end{align}
Here $\epsilon=-1$ for retarded time and $+1$ for advanced time.
The southern branch follows by equatorial reflection.
Along each generator that avoids the Kerr ring singularity, the
radial coordinate covers $0<r_{\mathrm{BS}}<\infty$ up to the first
caustic, where the transverse area element vanishes and
$r_{\mathrm{BS}}\to0$~\cite{QuasisphericalLightCones1998}.
Our code follows the generators through the regular part of the
$r_{\mathrm{BL}}=0$ disk onto the $r_{\mathrm{BL}}<0$ sheet and
uses the first caustic as the inner limit of the radial inversion.
We separate the BL coordinate singularities at the roots of
$\Delta_{\mathrm{K}}$ and evaluate the radial primitives in
Eqs.~\eqref{eq:kerr_optical_radius} and \eqref{eq:kerr_azimuth}
on each radial interval, with $\phi_{\mathrm{BS}}-\phi_{\mathrm{BL}}\to0$
at infinity.

In the outgoing patch, the angular shifts are $O(r_{\mathrm{BL}}^{-2})$
and $r_{\mathrm{BS}}=r_{\mathrm{BL}}+O(r_{\mathrm{BL}}^{-1})$.
Thus $h_{AB}=q_{AB}+O(r_{\mathrm{BS}}^{-2})$ and the Bondi shear
vanishes in this frame.

For a trial $r_{\mathrm{BL}}$ at fixed $\theta_{\mathrm{BS}}$,
we evaluate $I_{\mathcal{Q}}$ by numerical quadrature. Inverting the angular
elliptic integral in Eq.~\eqref{eq:kerr_polar_label} gives
\begin{equation}
 \theta_{\mathrm{BL}}=\arcsin\!\left[
 \sqrt{\lambda}\,\operatorname{sn}\!\left(
 \mathrm{K}(\lambda)-|a|I_{\mathcal{Q}},\,\lambda\right)
 \right],
 \label{eq:kerr_polar_inverse}
\end{equation}
where $\mathrm{K}$ is the complete elliptic integral of the first
kind and $\operatorname{sn}$ is the Jacobi elliptic sine. In both
functions, $\lambda$ denotes the squared elliptic modulus.
We use this relation and its angular derivative in
Eq.~\eqref{eq:kerr_areal_radius} to solve for $r_{\mathrm{BL}}$
at the prescribed $r_{\mathrm{BS}}$. If needed, $t_{\mathrm{BL}}$
and $\phi_{\mathrm{BL}}$ then follow directly from
Eqs.~\eqref{eq:kerr_null_time} and \eqref{eq:kerr_azimuth}.

%\bibliographystyle{apsrev4-2}
%\bibliography{ref1,refs}

%

\end{document}